\documentclass[twocolumn]{aastex701}

\begin{document}

\title{The Discovery of Two Warm DQs with Resolved Companions: The True Age of a Merger Remnant}

\author[orcid=0000-0001-6098-2235,sname='Kilic']{Mukremin Kilic} 
\affiliation{Homer L. Dodge Department of Physics and Astronomy, University of Oklahoma, 440 W. Brooks St., Norman, OK, 73019 USA}
\email[show]{kilic@ou.edu}

\author[orcid=0009-0004-1866-3643,sname='Galan Escorihuela']{Sergi Galán Escorihuela}
\affiliation{Alfons IV 65, 2-1, 08400 Granollers, Barcelona, Spain}
\email{labix7@gmail.com}

\author[orcid=0000-0003-2368-345X,sname='Bergeron']{Pierre Bergeron}
\affiliation{D\'epartement de Physique, Universit\'e de Montr\'eal, C.P. 6128, Succ. Centre-Ville, Montr\'eal, QC H3C 3J7, Canada}
\email[show]{bergeron@astro.umontreal.ca}

\author[orcid=0000-0002-9632-1436,sname='Blouin']{Simon Blouin}
\affiliation{Department of Physics and Astronomy, University of Victoria, Victoria BC V8W 2Y2, Canada}
\email{sblouin@uvic.ca}

\author[orcid=0000-0002-6153-9304,sname='Barrientos']{Manuel Barrientos}
\affiliation{Homer L. Dodge Department of Physics and Astronomy, University of Oklahoma, 440 W. Brooks St., Norman, OK, 73019 USA}
\email{mbarrientos@ou.edu}

\begin{abstract}

We use archival images to identify bound companions to two ultramassive warm DQ white dwarfs, which are confirmed through Gaia DR4 astrometry. 
Warm DQs have relatively short cooling ages and total age estimates of $\sim$1.5 Gyr under the assumption of single star evolution. We use the cooler companions
to estimate the total age of each binary. We find significant discrepancies between the ages of the warm DQs and their companions, providing evidence that the warm DQs
must be merger remnants. Hence, these systems were likely triples in the past. Unlike the recently discovered warm DQ + black hole system Gaia BH27, 
these are the first discoveries of warm DQs with luminous companions, and they provide the first measurements of the true age of each
system. Assuming pure H atmospheres for the cooler companions, we measure total ages of $4.4^{+1.7}_{-1.1}$ and $5.9^{+2.6}_{-1.4}$ Gyr for the two systems, respectively. 

\end{abstract}

\keywords{\uat{White dwarf stars}{1799} --- \uat{DQ stars}{1849}} 

\section{Introduction}

Gaia Data Release 2 revealed a split in the white dwarf sequence due to atmospheric composition, where H and He atmosphere white dwarfs are concentrated on two separate cooling
sequences labeled as A and B, respectively \citep{gaia18,bergeron19}. It also revealed an overdensity of objects, labeled
the Q-branch (where Q stands for ``Question?''), below the main white dwarf sequence with $M_G\sim13$. \citet{tremblay19} showed that this is exactly where the carbon/oxygen
interiors of white dwarfs go through crystallization. However, the release of latent heat from crystallization alone is insufficient to explain the observed pile-up in the cooling sequence
 \citep[e.g.,][]{kilic20}, and additional cooling delays from distillation of neutron-rich impurities like $^{22}$Ne is required \citep{bedard24}. \citet{cheng19} demonstrated that $\sim$6\%
 of high mass white dwarfs must experience cooling delays as large as 8 Gyr on the Q-branch. However, these statistical arguments could not be tested previously using independent
 clocks for Q-branch white dwarfs. 

The Q-branch is made up of mostly warm DQ (with atmospheric carbon) and DA (pure H atmosphere) white dwarfs \citep{gaia18,ould26}. Classical DQs are not part of the Q-branch. Those
have relatively low masses of $M\sim0.5~M_\odot$ \citep{coutu19,kilic25a}, and they are found below $T_{\rm eff}=10,000$ K. They form through the dredge-up of carbon from their interiors \citep{pelletier86}. Warm DQs, on the other hand, are primarily found above $T_{\rm eff}=10,000$ K. They are ultramassive ($M\gtrsim1~M_\odot$) and kinematically old, even though
they have relatively short cooling ages of $\sim$1 Gyr  \citep{dunlap15,kawka23}. Hence, they are likely merger remnants \citep{dufour08,hollands20,kilic24,kilic25b,ould26}. 

\citet{shen23} propose that mergers of $\sim1~M_\odot$ C/O core white dwarfs with the helium-rich cores of subgiant stars can explain the delayed Q-branch population.
They predict relatively large amounts of $^{22}$Ne and $^{26}$Mg in the cores of these merger remnants, which should lead to $\sim$4 Gyr extra cooling delays due to distillation.
Their binary population synthesis calculations find sufficient C/O white dwarf + subgiant mergers to explain the number of delayed Q-branch white dwarfs in the solar neighborhood. 

\begin{figure*}
\center
\includegraphics[width=7in, clip=true, trim=0in 0in 0in 0.5in]{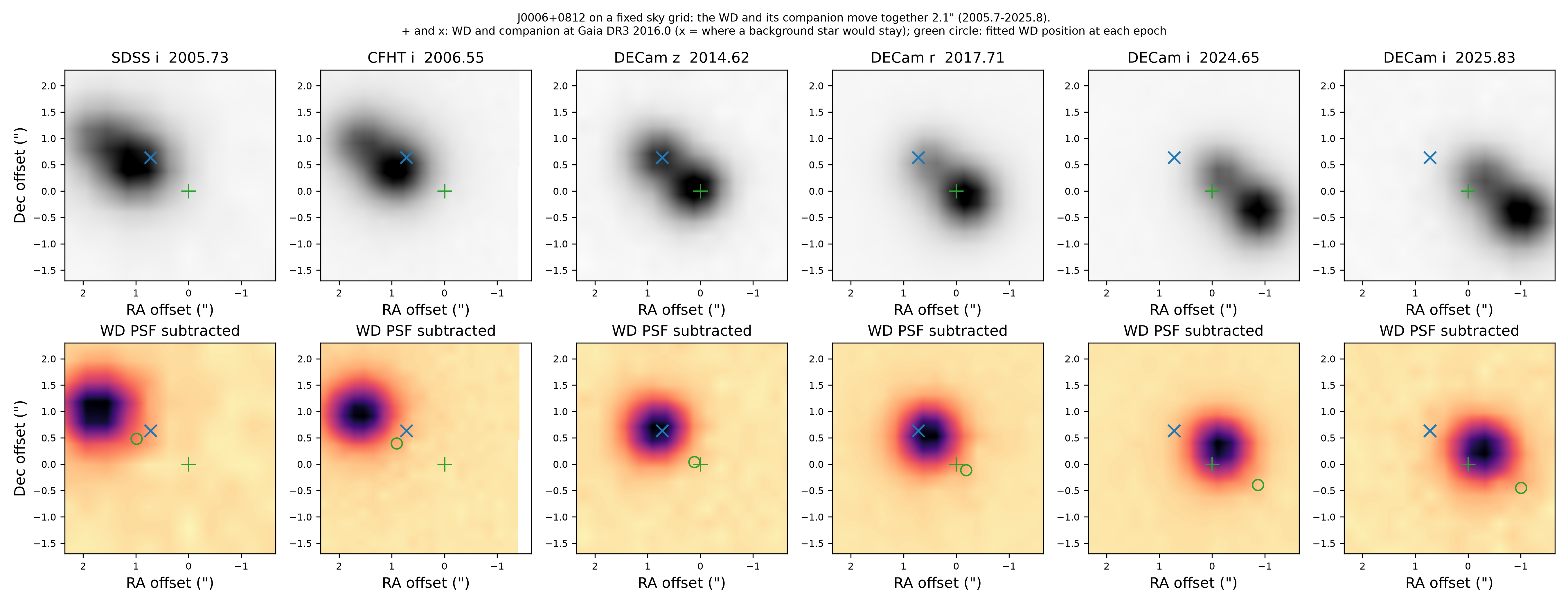}
\caption{{\it Top:} Motion of the J0006+0812 binary over a 20 year period. Gaia DR3 positions (2016 epoch) of the DQ white dwarf and its companion are shown as + and x in each panel.
{\it Bottom:} Same as above, but with the white dwarf PSF subtracted. The green circle marks the fitted position of the white dwarf in each image.}
\label{figframe0006} 
\end{figure*}

\begin{figure}
\center
\includegraphics[width=3.2in]{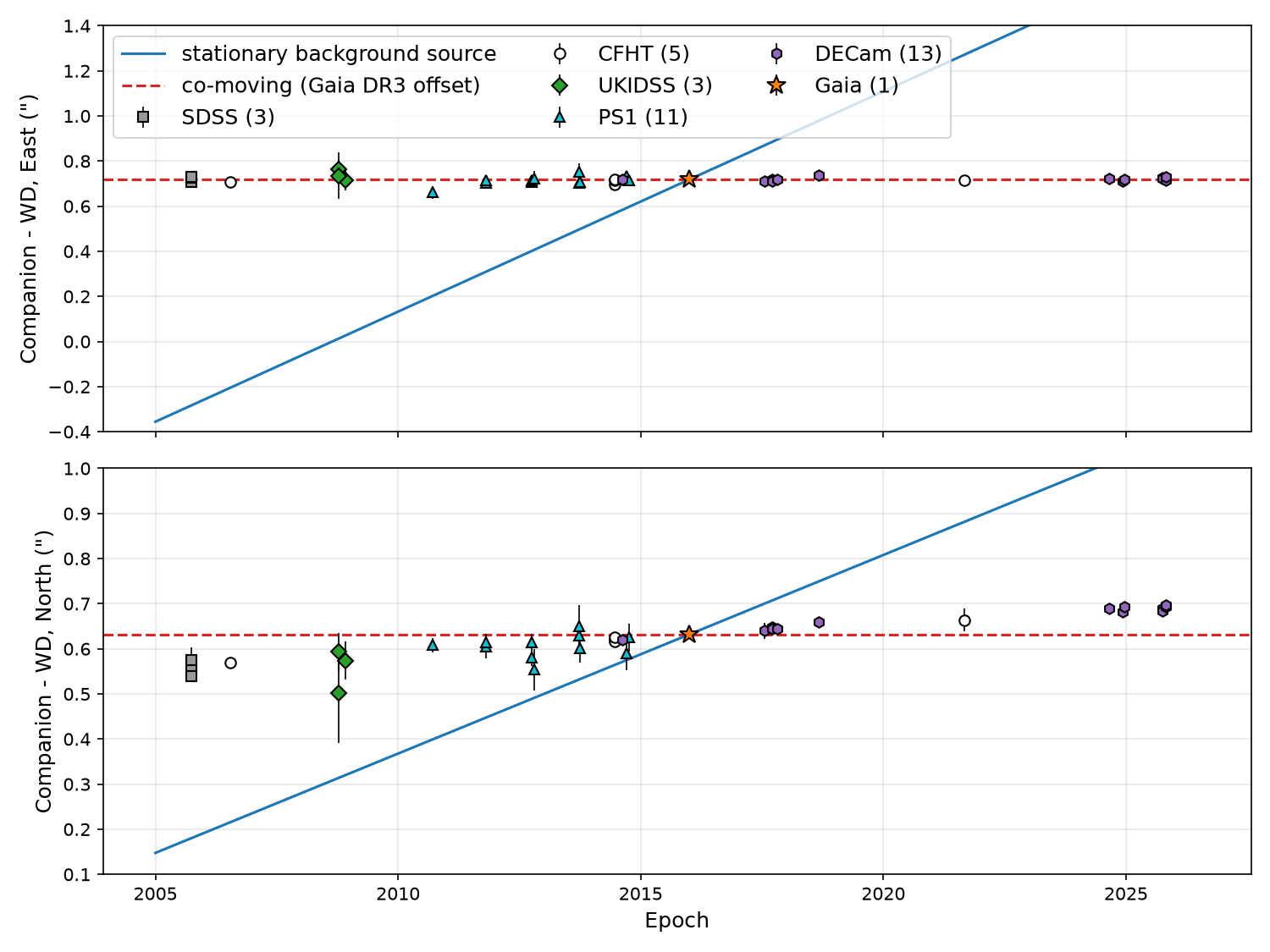}
\caption{The companion's offset from J0006+0812 in right ascension (top) and declination (bottom). The dashed red line shows the predicted position of a co-moving object,
whereas the solid blue line shows the position of a stationary background source. The cool companion to J0006+0812 is clearly bound.}
\label{figmotion} 
\end{figure}

Observational tests for multi-Gyr cooling delays in crystallized white dwarfs have been reported twice in the literature. \citet{venner23} identified a $\sim$60\% crystallized white dwarf
in the HD 190412 system, and found an empirical age anomaly of $+3.1\pm1.9$ Gyr. Similarly, \citet{barrientos24} identified 8 crystallized 
white dwarfs in wide binaries, and measured a cooling anomaly of $1.1\pm1.1$ Gyr. None of these measurements are statistically significant.

In this paper, we present the discovery of common proper motion companions to two warm DQ white dwarfs on the Q-branch. We demonstrate that both systems are bound, and
we use them to provide a measurement of the true age of each system. Section \ref{secdisc} presents the observational confirmation of these two systems, while Section \ref{secmodel} shows our model
fits to each system. We present the age measurements for both systems in Section \ref{seccon}, and conclude.

\section{The Discovery of Bound Companions to Two Warm DQs}
\label{secdisc}

Prior to Gaia DR4 on 2 Dec 2026 \citep{gaia26}, we searched for common proper motion companions to warm DQ white dwarfs within 100 pc using archival imaging, and identified two systems; GALEX
J000638.8+081247 (hereafter J0006+0812) and  LSPM J2059+1334 (hereafter J2059+1334).

\subsection{GALEX J000638.8+081247}

\begin{deluxetable}{lcccc}
\tablecolumns{5} \tablewidth{0pt}
\tablefontsize{\scriptsize}
\tablecaption{Observational Parameters\label{tabobs}}
\startdata
\\
\\
Object      & J0006+0812A                  & J0006+0812B                  & J2059+1334A                 &  J2059+1334B \\
Gaia DR4 & 2752056099423455744  & 2752056099422087296  & 1758536430493058944  & 1758536430491106176 \\
RA ($^\circ$)    & 1.661576                         &   1.661778                       &   314.896680                    & 314.896522\\
DEC ($^\circ$) & 8.212855                         &   8.213033                       &     13.572648                    &  13.572581\\
$\varpi$ (mas) & $12.27 \pm 0.07$            &  $11.42 \pm 0.20$            &  $11.40 \pm 0.08$            & $11.65 \pm 0.41$ \\
$\mu_{\rm RA}$ (mas yr$^{-1}$) & $-97.39 \pm 0.05$ & $-97.69 \pm 0.11$ & $53.73 \pm 0.04$ & $53.45 \pm 0.14$ \\
$\mu_{\rm DEC}$ (mas yr$^{-1}$) & $-44.05 \pm 0.04$ & $-38.10 \pm 0.09$ & $129.02 \pm 0.04$ & $137.73 \pm 0.13$\\
$G$         & 17.49      &     18.75     &        17.79  &  19.31 \\
$g$          & $17.45\pm0.06$   & $19.00\pm0.12$   &   $17.77\pm0.04$  &  $19.74\pm0.12$ \\
$r$           & $17.67\pm0.06$   & $18.72\pm0.09$   &   $17.94\pm0.03$  &  $19.23\pm0.06$ \\
$i$           & $17.94\pm 0.06$  & $18.65\pm0.07$   &   $18.17\pm0.03$  &  $19.18\pm0.05$ \\
$z$          & $18.14\pm0.07$   & $18.67\pm0.07$   &   $18.43\pm0.03$  &   $19.07\pm0.04$ \\
$y$          & $18.33\pm0.09$   & $18.65\pm0.12$   &  \nodata                 & \nodata \\
\enddata
\tablenote{$\varpi$ includes the tentative parallax bias correction reported in Gaia DR4.}
\end{deluxetable}

J0006+0812 (Gaia DR4 2752056099423455744) is a previously known warm DQ white dwarf 81 pc away with $G=17.49$. \citet{kilic25b} found that the best-fitting model with
$T_{\rm eff} = 11\,983$ K and $M=1.02~M_\odot$ matches the atomic carbon features reasonably well in the spectrum of this star, but it also predicts molecular carbon features
that are not observed (see their Figure 9). They were able to obtain a much better fit to the spectrum by arbitrarily increasing the temperature to 13\,000 K, which resulted
in a worse photometric fit. It turns out that there is a simple explanation for this problem; the photometry for J0006+0812 is contaminated in the redder filters due to a close
companion. 

Figure \ref{figframe0006} shows the field around J0006+0812 based on archival images from the SDSS, CFHT, and DECam over a 20 year baseline. 
J0006+0812 displays a proper motion of $\mu_{\rm RA} = -97.62 \pm 0.29$ and $\mu_{\rm DEC}=-44.03 \pm 0.24$ mas yr$^{-1}$ based on these archival data.
Gaia DR4 reports proper motions of $-97.39 \pm 0.05$ and $-44.05 \pm 0.04$ mas yr$^{-1}$ in RA and DEC, which are much more precise, but consistent with our estimates based
on ground-based imaging data.
J0006+0812 has a nearby faint Gaia source $0.96\arcsec$ away at a position angle of $48.2^{\circ}$, Gaia DR4 2752056099422087296, with $G=18.75$.  
Gaia DR3 positions (2016 epoch) of the DQ white dwarf and its companion are shown as + and x in each panel of the figure. The bottom panels show the same images, but with the white dwarf
PSF subtracted. The green circle marks the fitted position of the white dwarf in each image. Clearly, this nearby source is moving with J0006+0812. 

\begin{figure*}
\center
\includegraphics[width=7in, clip=true, trim=0in 0in 0in 0.4in]{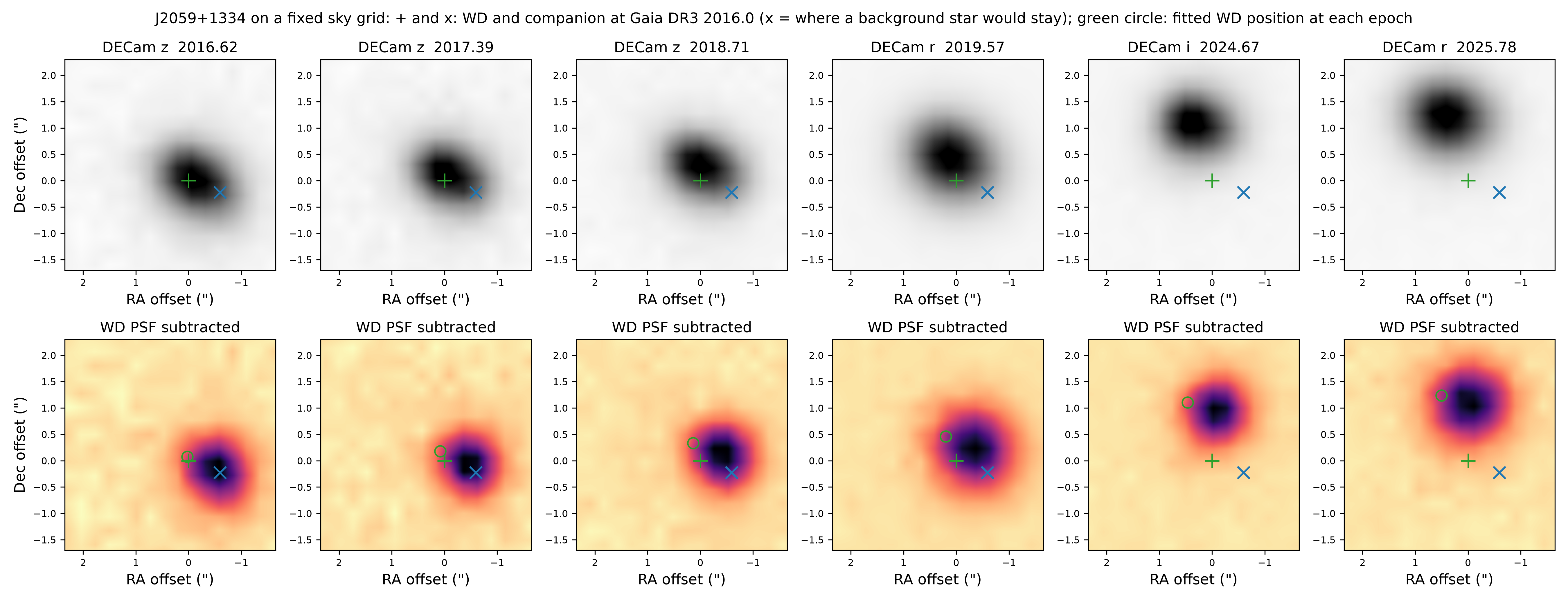}
\caption{Motion of the J2059+1334 binary over a 10 year period. Gaia DR3 positions (2016 epoch) of the DQ white dwarf and its companion are shown as + and x in each panel.
{\it Bottom:} Same as above, but with the white dwarf PSF subtracted. The green circle marks the fitted position of the white dwarf in each image.}
\label{figframe2059} 
\end{figure*}

Figure \ref{figmotion} shows the companion's offset from J0006+0812 based on 36 resolved measurements of the companion. We create empirical PSFs using isolated field stars in each image,
and fit the positions of J0006+0812 and its companion together. The dashed red line shows the predicted position of a co-moving object, whereas the solid blue line shows the position of a
stationary background source. After correcting for differential chromatic refraction (DCR), we confirm common proper motion, and constrain the relative motion between the companion
and J0006+0812 to ($+0.4 \pm 0.4, +6.6 \pm 0.5$ mas yr$^{-1}$) in RA and DEC, respectively. Gaia DR4 reports $\mu_{\rm RA} =-97.69 \pm 0.11$ and $\mu_{\rm DEC} =-38.10 \pm 0.09$
for the companion, and a relative motion between the companion and J0006+0812 of ($-0.30\pm0.12, +5.95\pm0.09$ mas yr$^{-1}$) in RA and DEC, respectively. Again, these are consistent
but more precise than our estimates. The relative motion in DEC is consistent with a binary orbital period $\sim$600 years, though the orbit is unconstrained in Gaia DR4 and our analysis given
the 20 year baseline of our measurements. Table \ref{tabobs} gives the positions and de-blended $grizy$ photometry of both components of the J0006+0812 system based on our PSF fits. 

Gaia DR4 parallax measurements for J0006+0812 and its companion, $12.27 \pm 0.07$ versus $11.42 \pm 0.20$ mas, are $4\sigma$ discrepant. The companion has a re-normalised unit weight
error (RUWE) value of 1.36, which indicates excess astrometric scatter. Fitting the DR4 epoch astrometry \citep{gaia26binary} of the companion in 17 transits where J0006+0812 lies $0.70-0.88\arcsec$ away along
the Gaia scan direction, we obtain parallaxes of $12.26\pm0.11$ and $12.40\pm0.24$ mas for J0006+0812 and its companion, respectively. These are consistent with the Gaia DR4 parallax
measurement of J0006+0812. For comparison, the transits where J0006+0812 lies $0.2-0.45\arcsec$ away along the scan direction give a smaller parallax. Hence, the discrepant parallax
measurements in Gaia DR4 are likely due to problems with measuring the position of the faint companion in the Gaia data. 

J0006+0812 also has a Non-Single Stars (NSS) Resolved Pair solution in Gaia DR4 with Transit Unit-Weight Error (TUWE) estimates of 1.02 and 0.94 for the primary and secondary stars. This
solution identifies the companion at a separation of 962 mas (78.6 AU) at a position angle of $48.2^{\circ}$. This solution finds a difference in proper motion of $\mu_{\rm RA}= 0.86 \pm 0.15$
and $\mu_{\rm DEC}= 5.87 \pm 0.10$ mas yr$^{-1}$ between the primary and secondary stars in the system. Based on these arguments, we conclude that J0006+0812 and its companion are
bound.

\subsection{LSPM J2059+1334}

LSPM J2059+1334 (Gaia DR4 1758536430493058944) was classified as a DB: based on its Gaia XP spectrum \citep{vincent24}, but it is actually a warm DQ white dwarf confirmed
through SDSS DR20 \citep{sdss26} spectra, see Section \ref{secmodel}. It is located 88 pc away from the Sun, and it has a Gaia neighbor, Gaia DR4 1758536430491106176,
$0.6\arcsec$ (53 AU) away from it. The DQ white dwarf has $G=17.79$, whereas the nearby source is much fainter with $G=19.31$. Based on archival imaging data prior to Gaia DR4 (see
below), J2059+1334 displays a proper motion of ($+54.37 \pm 0.35, +127.65 \pm 0.25$ mas yr$^{-1}$) in RA and DEC, respectively.  For comparison, Gaia DR4 reports more precise values
of  ($+53.73 \pm 0.04, +129.02 \pm 0.04$ mas yr$^{-1}$). J2059+1334 has a tangential velocity of 58 km s$^{-1}$, which places it in the delayed Q-branch
population, but it is missing from the 100 pc sample of \citet{ould26} because the companion's light reddens the Gaia {\rm BP-RP} and moves it out of the Q-branch region in color-magnitude
diagrams.

The top panels in Figure \ref{figframe2059} show the field around J2059+1334 based on archival DECam images over a 10 year baseline. The bottom panels show the same images after
the white dwarf PSF is subtracted. The North-East proper motion of the DQ white dwarf is clear in the top panels, and that of the redder/cooler companion in the bottom panels. 
Gaia DR4 confirms this binary through parallax measurements: $11.40 \pm 0.08$ mas  for the DQ versus $11.65 \pm 0.41$ mas for the companion. Gaia DR4 also reports a
relative motion between the companion and J2059+1334 as $-0.28 \pm 0.15$ and  $8.71	\pm 0.14$ mas yr$^{-1}$ in RA and DEC, respectively.
This relative motion is consistent with a relatively long binary orbital period $\sim$400 years, but the orbit is relatively unconstrained given the 10 year baseline of our measurements.
There is no NSS resolved pair solution available for J2059+1334. Positions and resolved photometry of both sources in J2059+1334 are included in Table \ref{tabobs}. 

Gaia DR4 flags both DQs in J0006+0812 and J2059+1334 as photometrically variable. However, the $G$-band flux is $\sim$20\% higher for both DQs when the companion is within
$0.2\arcsec$ along the scan axis. For J0006+0812, the DQ is constant to within 0.6\% when the companion is beyond $0.8\arcsec$ along the scan axis.  Hence, the photometric variability
reported in Gaia is most likely due to scan-angle-dependent signal of close pairs described by \citet{holl23}. For J2059+1334, the companion is always within $0.6\arcsec$ along the scan axis,
which is a problem for constraining photometric variability. If we limit the $G$-band light curve to the transits when the companion is beyond $0.2\arcsec$,
then J2059+1334's $G$-band flux appears to be constant at the 2-3\% level. Hence, there is no evidence of significant photometric variability in either system.

\section{Model Atmosphere Analysis}
\label{secmodel}

\subsection{Warm DQs}

\begin{figure*}
\center
\includegraphics[width=3in, clip=true, trim=0.4in 0.8in 0.3in 1.1in]{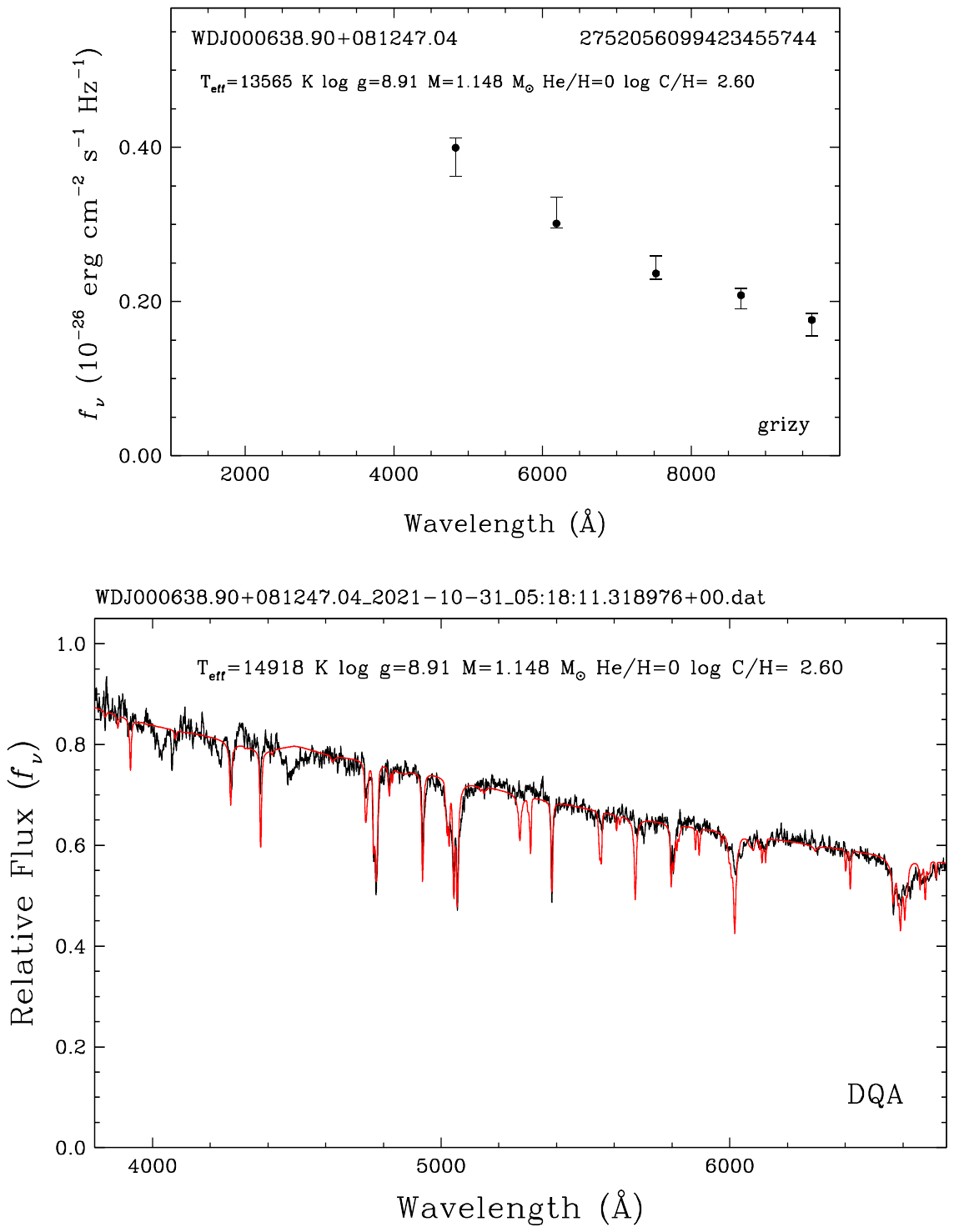}
\includegraphics[width=3in, clip=true, trim=0.4in 0.8in 0.3in 1.1in]{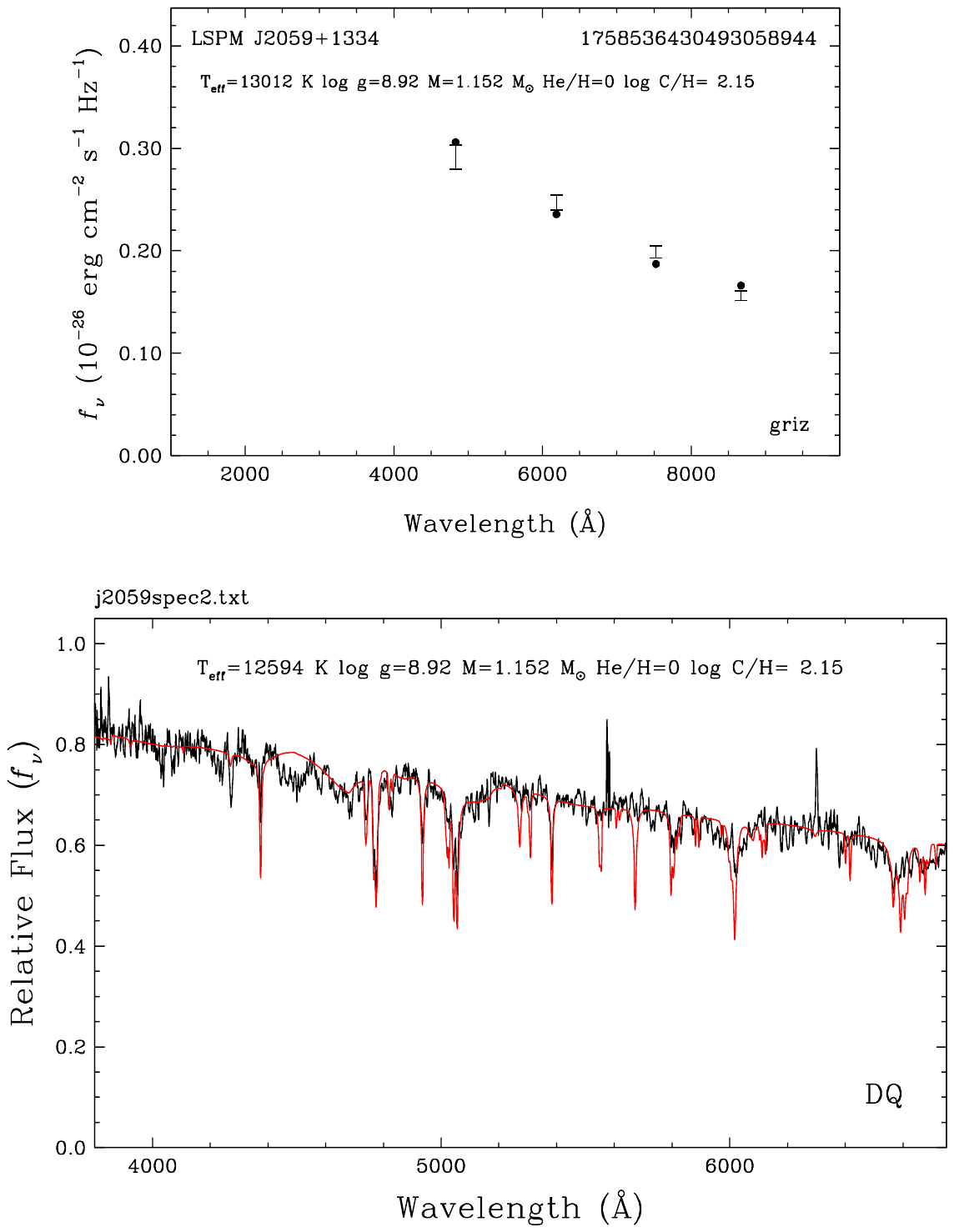}
\caption{Model atmosphere fits to the DQ white dwarfs in J0006+0812 (left) and J2059+1334 (right). The top and bottom panels show the
photometric and the spectroscopic fits, respectively.}
\label{figfit} 
\end{figure*}

\begin{figure*}
\center
\includegraphics[width=3.2in, clip=true, trim=0.9in 6.3in 1in 1.1in]{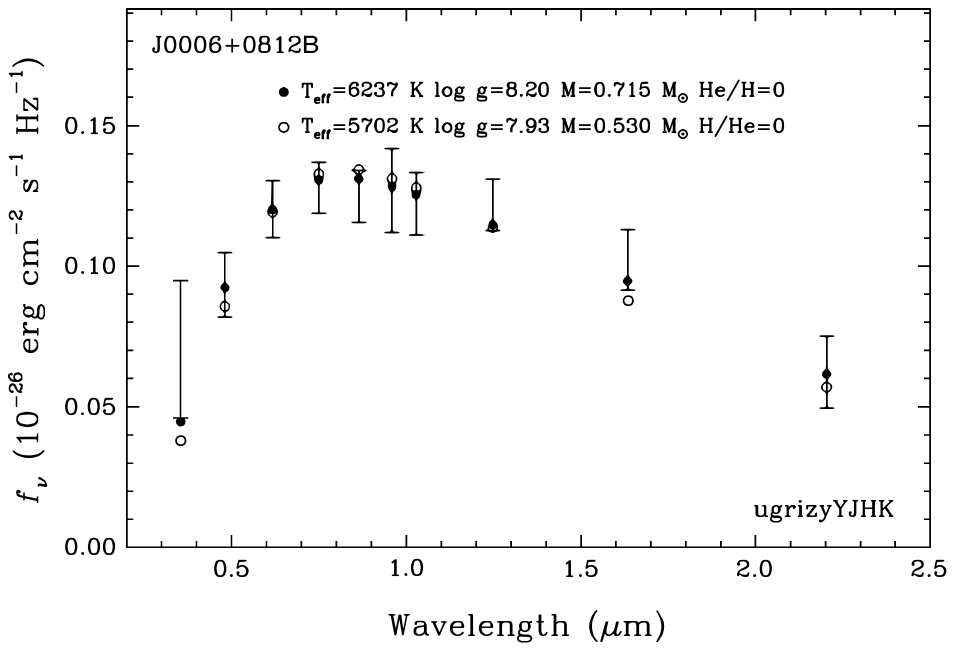}
\includegraphics[width=3.2in, clip=true, trim=0.9in 6.3in 1in 1.1in]{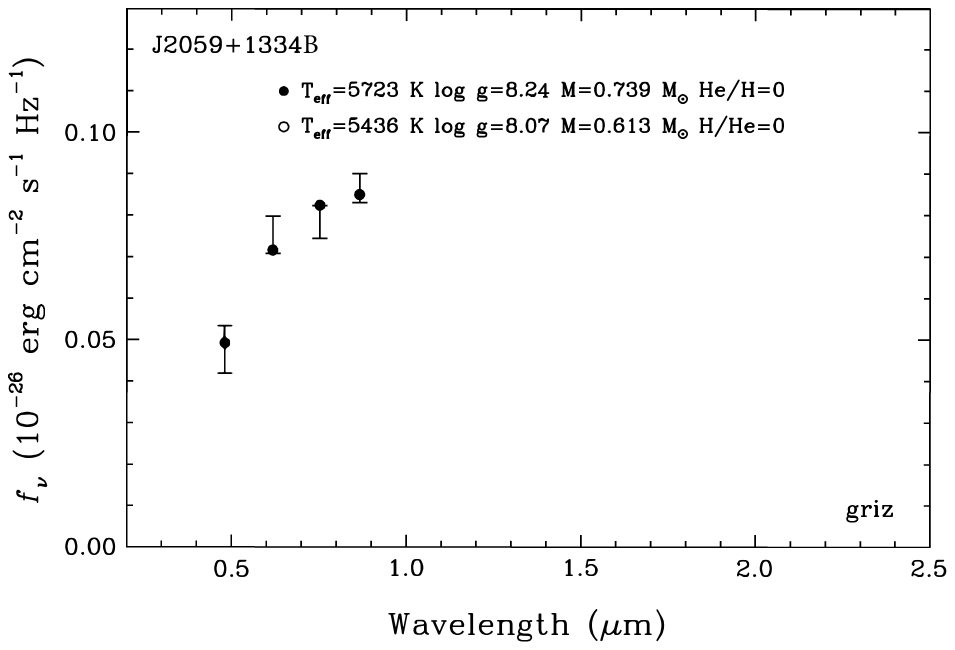}
\caption{Model atmosphere fits to the cool companions of J0006+0812 (left) and J2059+1334 (right) under the assumption of pure H (filled dots) and pure He (open circles) atmospheres.}
\label{figsed} 
\end{figure*}

Helium is essentially invisible in warm DQs \citep{hollands20}; He lines are never observed in warm DQ spectra, and it is possible to fit all warm DQ
white dwarfs with C+H atmospheres \citep{kilic25b}. Furthermore, the amount of helium present has minimal impact on the temperature and mass estimates for warm DQs.
For the analysis of the two warm DQs here, we rely on the He-free model atmosphere grid presented in \citet{kilic25b}. We use the optical spectrum to determine the C/H ratio, along with an
independent estimate of the effective temperature, while assuming the photometric $\log{g}$. The photometric fit provides independent measurements of $T_{\rm eff}$ and $\log{g}$, with
$\log$ C/H constrained by spectroscopy. We iterate between the spectroscopic and photometric fits until a consistent solution is achieved.

Figure \ref{figfit} shows the results from our model atmosphere analysis. The best-fitting model for J0006+0812 (left panels) has $T_{\rm eff} = 13565 \pm 1828$ K,
$\log{g}=8.91^{+0.13}_{-0.10}$, $M=1.148^{+0.068}_{-0.065}~M_\odot$, and $\log$ C/H =  2.6. This temperature is consistent with the spectroscopic temperature within the
errors, and it avoids the photometric contamination problems in the previous analysis presented in \citet{kilic25b}, since it relies on PSF photometry of both components in the system.
The cooling age of the DQ white dwarf in the system is $1.33_{-0.38}^{+0.46}$ Gyr.
 
The right panels in Figure \ref{figfit} show the results for J2059+1334. The best-fitting model has $T_{\rm eff} = 13012 \pm 826$ K, $\log{g}=8.92 \pm 0.05$, $M=1.152 \pm 0.030~M_\odot$,
and $\log$ C/H = 2.15. The photometric temperature is entirely consistent with the spectroscopic estimate within the errors. The cooling age of the DQ white dwarf in J2059+1334 is
$1.46^{+0.21}_{-0.19}$ Gyr. 
 
\subsection{Companions}

Due to the small angular separations of $\sim$0.6-$0.96\arcsec$ for J0006+0812 and J2059+1334, we do not have spectra of their relatively faint companions ($G=$18.75-19.31) available. However, their absolute magnitudes and colors, $M_G=14.19$ and $g-r=0.28$ for J0006+0812B and $M_G=14.59$ and $g-r=0.51$ for J2059+1334B, confirm both companions
as cool white dwarfs. Figure \ref{figsed} shows our model fits to the resolved photometry of the companions using pure H (filled dots) and pure He (open circles) atmosphere white dwarf models. 

The companion to J0006+0812 is best fit by a pure H atmosphere model with $T_{\rm eff}=6237 \pm 385$ K, $\log{g}=8.20^{+0.09}_{-0.08}$, $M=0.715_{-0.071}^{+0.084}~M_\odot$, and a cooling age of $3.38_{-0.97}^{+1.03}$ Gyr. For a pure He atmosphere, the parameters change to $T_{\rm eff}=5702 \pm 372$ K, $\log{g}=7.93^{+0.12}_{-0.10}$, $M=0.530_{-0.082}^{+0.105}~M_\odot$, and a cooling age of $2.87_{-0.84}^{+1.69}$ Gyr. 

The companion to J2059+1334 appears to be cooler, with $T_{\rm eff}=5723 \pm 371$ K, $\log{g}=8.24^{+0.12}_{-0.10}$, $M=0.739_{-0.091}^{+0.108}~M_\odot$, and cooling age of $4.82_{-1.25}^{+1.92}$ Gyr
for a pure H composition. For a pure He atmosphere, the parameters change to $T_{\rm eff}=5436 \pm 417$ K, $\log{g}=8.07^{+0.16}_{-0.13}$, $M=0.613_{-0.112}^{+0.147}~M_\odot$, and a cooling age of 
$4.99_{-1.87}^{+1.70}$ Gyr. 

\section{Discussion}
\label{seccon}

\subsection{The True Ages of Warm DQs}

We used archival imaging data from various sources to identify common proper motion companions to two warm DQ white dwarfs in the 100 pc sample. In both cases, the companions
are relatively red and cool, with $T_{\rm eff}\sim6000$ K. These companions provide an independent age measurement for these systems.

We use the {\tt wdwarfdate} package \citep{kiman22} with the PARSEC-based initial-final-mass relation (IFMR) from \citet{cummings18} to estimate the initial mass and progenitor lifetimes
for each star. These estimates are appropriate for the cooler companions that have likely gone through isolated evolution, but not for the ultramassive warm DQs that are likely merger
remnants. Hence, this should be treated as a counterfactual exercise showing what age would be obtained for the warm DQs if single-star evolution were assumed:
the warm DQ in J0006+0812 would have an initial-mass of $M=6.61^{+0.73}_{-0.82}~M_\odot$ with a main-sequence lifetime
of $0.06^{+0.02}_{-0.01}$ Gyr. Hence, the total age of J0006+0812A would be $1.39_{-0.38}^{+0.46}$ Gyr. On the other hand, the cooler companion, J0006+0812B, has an initial mass
of $M=2.25^{+0.59}_{-0.65}~M_\odot$ (for the pure H atmosphere solution), a progenitor life-time of $1.05^{+1.32}_{-0.51}$ Gyr, and a total age of $4.43^{+1.67}_{-1.10}$ Gyr. 
Hence, there would be an age discrepancy of $3.04^{+1.71}_{-1.19}$ Gyr between the two components. The total age of J0006+0812B would be
$7.88^{+4.27}_{-3.07}$ Gyr if it has a pure He atmosphere, which would indicate an even larger age discrepancy (though also with larger errors) of $6.49^{+4.29}_{-3.10}$ Gyr.

Similarly, the warm DQ in J2059+1334 would have an initial mass of $6.91^{+0.46}_{-0.47}~M_\odot$ and a progenitor lifetime of $0.05 \pm 0.01$ Gyr under the assumption of single star
evolution. Hence, the total age of J2059+1334A would be $1.51^{+0.21}_{-0.19}$ Gyr. The companion, J2059+1334B, has an initial mass of $2.25^{+0.75}_{-0.73}~M_\odot$ (for the pure H
atmosphere solution), a progenitor lifetime of $1.05^{+1.73}_{-0.59}$ Gyr, and a total age of  $5.87^{+2.58}_{-1.38}$ Gyr. Hence, there would be an age discrepancy of $4.36^{+2.59}_{-1.40}$ Gyr. If the companion has a pure He atmosphere, its total age would be $8.22^{+4.55}_{-2.69}$ Gyr, which would indicate an age discrepancy  of $6.71^{+4.55}_{-2.70}$ Gyr. 

Without spectra, we tested only pure-H and pure-He atmosphere solutions for the companions, leaving open mixed H/He compositions, and trace metals or carbon. Potential
systematics in the de-blended photometry can also impact the age estimates. Follow-up spectroscopy of the companions to J0006+0812 and J2059+1334 would be helpful in
constraining the atmospheric compositions and the total ages of each system more precisely.

In order to test the sensitivity of the age estimates to the adopted evolutionary models, IFMR, and the metallicity, we repeat our calculations using the
MIST white dwarf models for C/O white dwarfs from \citet{bauer26} and ultramassive white dwarfs from \citet{camisassa19}. We test three different IFMR prescriptions:
MIST and PARSEC based IFMR from \citet{cummings18} and that of \citet{cunningham24}. We explore the impact of the metallicity using progenitor models with [Fe/H] = $-0.25$, 0, and
+0.25 \citep{rebassa21}. We also account for systematic uncertainties in the white dwarf models from chemical stratification of the core, thickness of the helium envelope, the hydrogen
content, and the conductive opacities \citep{blouin20b,pathak25}. 

The dominant systematic age uncertainty is due to the unknown metallicity of the progenitors: increasing the metallicity from  [Fe/H]$=-0.25$ to
+0.25 leads to a $\sim0.5$ Gyr larger age discrepancy  due to the longer progenitor lifetimes of the companions, whereas the choice of the IFMR leads to systematic differences of $\sim0.15$
Gyr. However, the age discrepancies survive in every model choice tested. In all nine runs (three IFMRs $\times$ three progenitor metallicities), the companions (assuming pure H atmospheres)
are 2.7 to 3.3 Gyr (J0006+0812) and 4.0 to 4.6 Gyr (J2059+1334) older than the warm DQs. Pure helium atmosphere solutions for the companions result in age differences of 6-7 Gyr,
though with large errors.

\subsection{Additional Warm DQs with Companions}

Among the sample of warm DQs identified through GALEX FUV photometry or DESI DR1 spectra \citep{kilic25b,kilic26a,kilic26b}, there are two more objects where Gaia DR4
astrometry indicates binary companions. The first object, the DAQ WD J030446.58$-$642628.33 (Gaia DR4 4720049658213446400) has an NSS-two-body orbit solution with a period of
$55.2\pm0.1$ d. The semi-major axis of the solution is $1.1\pm0.1$ mas. This system presents an interesting case of a relatively short period binary companion to a DAQ. The model fits
presented in Figure 4 of \citet{kilic25b} for that star does not reveal any obvious signs of a companion, though the GALEX FUV and NUV photometry are not reproduced well by the best-fitting model. Fits to Gaia DR4 epoch astrometry \citep{gaia26binary} indicate an inclination of $i=52^{+6}_{-7}$ deg, which translates to a companion mass of $\gtrsim0.6~M_\odot$, depending on
how much light, if any, the companion contributes to the system. Follow-up radial velocity observations as well as additional astrometry from Gaia DR5 would be helpful in further characterization of this relatively short period binary.

The second object, the magnetic DQ WD J173708.52+242024.77 (Gaia DR4 4557629495620225792), was recently identified as a white dwarf plus $8.9\pm0.3~M_\odot$ black hole
(Gaia BH 27) binary with a 16.3 yr orbit by \citet{elbadry26}. This system shows photometric variability over the 21.7 min spin period of the DQ white dwarf, and it becomes the nearest known black hole. 
Given the relatively high mass of the DQ white dwarf, its rapid rotation, and magnetic field strength of $B\sim3.4$ MG, \citet{elbadry26} classifies this system as a double white dwarf
merger remnant (DQ) with a black hole companion. Hence, this was likely a triple system in the past. The cooling age of WD J173708.52+242024.77 is about 0.7 Gyr, which represents the time since the binary white dwarf merger event. 
Since the companion is a black hole, there is no way to estimate the total age of this system. This is why the discoveries of the luminous companions to the two warm DQs in this paper,
J0006+0812 and J2059+1334, are interesting, as they enable us to measure the total ages of these warm DQs using their companions.

\subsection{The Formation Scenarios and Multi-Gyr Cooling Delays}

The formation scenarios for warm DQs remain uncertain. \citet{shen23} propose that mergers of $\sim1~M_\odot$ C/O white dwarfs with the $\sim0.2~M_\odot$ He-cores of subgiant stars can
lead to Q-branch white dwarfs that go through a distillation process with multi-Gyr cooling delays. Studying warm DQs in the 100 pc sample, \citet{ould26} find that the delayed Q-branch
population does not show evidence of magnetism or rapid rotation. Hence, they favor the subgiant + white dwarf formation channel, though the magnetic field produced in a binary white dwarf
merger may decay during the long cooling timescales \citep[perhaps during the distillation process,][]{kilic26a}. 

As mentioned above, the rapidly rotating magnetic DQ WD J173708.52+242024.77 in Gaia BH27 clearly favors a binary white dwarf merger scenario. However, the formation
channels for J0006+0812 and J2059+1334 are unclear. The latter has a relatively large tangential velocity, and it belongs to the delayed Q-branch population. There is no evidence of magnetism or rapid rotation in J0006+0812 and J2059+1334. 

In the \citet{shen23} merger scenario, the delayed Q-branch white dwarfs form predominantly through a single formation channel, where the white dwarf progenitor fills its Roche lobe on the asymptotic giant branch and initiates common envelope evolution, which shrinks the binary. The companion then fills its Roche lobe as a subgiant $<1$ Gyr later. Hence, including the
$\sim0.1$ Gyr progenitor lifetime of a $\sim1~M_\odot$ white dwarf, the merger should occur within $<1.1$ Gyr of the formation of the system. 
The total age is then the sum of the time to merger ($<1.1$ Gyr), the cooling age of the remnant (1.3-1.5 Gyr for the two warm DQs presented here), and the elapsed fraction of the
distillation delay (0 to $\sim4.2$ Gyr according to \citealt{shen23}).

For pure H atmosphere companions, the total ages exceed the warm DQ cooling ages by $3.1^{+1.7}_{-1.2}$ and $4.4^{+2.6}_{-1.4}$ Gyr for J0006+0812 and J2059+1334, respectively. 
Including $<1.1$ Gyr for the time to merger leaves $\gtrsim2$ and 3.3 Gyr to be explained by additional cooling delays, before accounting for the uncertainties in the ages. These are comparable to
the $\sim$4.2 Gyr delay from $^{22}$Ne and $^{26}$Mg distillation in the fiducial $1.2~M_\odot$ model of \citet{shen23}, though our two targets may have experienced only part of the
total delay. Pure He atmosphere companions would indicate even longer distillation delays, but the larger uncertainties of $\gtrsim3$ Gyr on those ages preclude a meaningful test.

These estimates are only illustrative. The progenitor masses and pre-merger evolution of these systems are unconstrained, and the distillation delay depends on the remnant mass
and on the unknown amounts of hydrogen and dredged-up carbon in the merger. The time to merger and the distillation delay are also degenerate: without any extra delay, mergers
$\sim3$-4 Gyr after formation would be required. This is longer than expected in the dominant white dwarf + subgiant merger channel of \citet{shen23}, but it could be possible for other
merger channels including double white dwarf mergers with long inspiral times. 

\citet{wu22} demonstrated that C/O + He white dwarf mergers can produce ultramassive C/O core white dwarfs if the total mass is $\leq1.2~M_\odot$. Under sufficiently high-metallicity
conditions, such mergers may also lead to Q branch white dwarfs with long cooling delays. Hence, the age discrepancies are consistent with the expected cooling delays from $n$-rich
impurities like $^{22}$Ne, but do not uniquely favor this interpretation. Regardless of the exact formation channel, it is clear that these warm DQs are much older than they appear, and
that they most likely formed in triple systems where the inner binary merged.

\begin{acknowledgements}

This work is supported in part by the NSF under grant AST-2508429, and the NASA under grants 80NSSC24K0380 and 80NSSC24K0436.

We used AI models, primarily Anthropic’s Claude Opus 5.5, in data analysis. All of the figures were prepared and verified by the authors using original code. 
Although AI models accelerated the analysis, the human authors designed and executed all steps of the presented work.

This work has made use of data from the European Space Agency (ESA) mission Gaia (https://www.cosmos.esa.int/gaia), processed by the Gaia Data Processing and Analysis Consortium (DPAC, https://www.cosmos.esa.int/web/gaia/dpac/consortium). Funding for the DPAC has been provided by national institutions, in particular the institutions participating in the Gaia Multilateral Agreement.

\end{acknowledgements}


\begin{thebibliography}{}
\expandafter\ifx\csname natexlab\endcsname\relax\def\natexlab#1{#1}\fi
\providecommand{\url}[1]{\href{#1}{#1}}
\providecommand{\dodoi}[1]{doi:~\href{http://doi.org/#1}{\nolinkurl{#1}}}
\providecommand{\doeprint}[1]{\href{http://ascl.net/#1}{\nolinkurl{http://ascl.net/#1}}}
\providecommand{\doarXiv}[1]{\href{https://arxiv.org/abs/#1}{\nolinkurl{https://arxiv.org/abs/#1}}}

\bibitem[{{Arenou} {et~al.}(2026){Arenou}, {Panuzzo}, {Leclerc}, {Halbwachs},
  {Faes}, {Roux}, {Bastian}, {Gavras}, {Steidelm{\"u}ller}, {Klioner}, \&
  et~al.}]{gaia26binary}
{Arenou}, F., {Panuzzo}, P., {Leclerc}, N., {et~al.} 2026, arXiv e-prints,
  arXiv:2612.04623, \dodoi{10.48550/arXiv.2612.04623}

\bibitem[{{Barrientos} {et~al.}(2024){Barrientos}, {Kilic}, {Bergeron},
  {Blouin}, {Brown}, \& {Andrews}}]{barrientos24}
{Barrientos}, M., {Kilic}, M., {Bergeron}, P., {et~al.} 2024, \apj, 973, 88,
  \dodoi{10.3847/1538-4357/ad6303}

\bibitem[{{Bauer} {et~al.}(2026){Bauer}, {Dotter}, {Conroy}, {Cunningham},
  {Park}, \& {Tremblay}}]{bauer26}
{Bauer}, E.~B., {Dotter}, A., {Conroy}, C., {et~al.} 2026, \apjs, 283, 41,
  \dodoi{10.3847/1538-4365/ae401e}

\bibitem[{{B{\'e}dard} {et~al.}(2024){B{\'e}dard}, {Blouin}, \&
  {Cheng}}]{bedard24}
{B{\'e}dard}, A., {Blouin}, S., \& {Cheng}, S. 2024, \nat, 627, 286,
  \dodoi{10.1038/s41586-024-07102-y}

\bibitem[{{Bergeron} {et~al.}(2019){Bergeron}, {Dufour}, {Fontaine}, {Coutu},
  {Blouin}, {Genest-Beaulieu}, {B{\'e}dard}, \& {Rolland }}]{bergeron19}
{Bergeron}, P., {Dufour}, P., {Fontaine}, G., {et~al.} 2019, \apj, 876, 67,
  \dodoi{10.3847/1538-4357/ab153a}

\bibitem[{{Blouin} {et~al.}(2020){Blouin}, {Shaffer}, {Saumon}, \&
  {Starrett}}]{blouin20b}
{Blouin}, S., {Shaffer}, N.~R., {Saumon}, D., \& {Starrett}, C.~E. 2020, \apj,
  899, 46, \dodoi{10.3847/1538-4357/ab9e75}

\bibitem[{{Camisassa} {et~al.}(2019){Camisassa}, {Althaus}, {C{\'o}rsico}, {De
  Ger{\'o}nimo}, {Miller Bertolami}, {Novarino}, {Rohrmann}, {Wachlin}, \&
  {Garc{\'\i}a-Berro}}]{camisassa19}
{Camisassa}, M.~E., {Althaus}, L.~G., {C{\'o}rsico}, A.~H., {et~al.} 2019,
  \aap, 625, A87, \dodoi{10.1051/0004-6361/201833822}

\bibitem[{{Cheng} {et~al.}(2019){Cheng}, {Cummings}, \& {M{\'e}nard}}]{cheng19}
{Cheng}, S., {Cummings}, J.~D., \& {M{\'e}nard}, B. 2019, \apj, 886, 100,
  \dodoi{10.3847/1538-4357/ab4989}

\bibitem[{{Coutu} {et~al.}(2019){Coutu}, {Dufour}, {Bergeron}, {Blouin},
  {Loranger}, {Allard}, \& {Dunlap}}]{coutu19}
{Coutu}, S., {Dufour}, P., {Bergeron}, P., {et~al.} 2019, \apj, 885, 74,
  \dodoi{10.3847/1538-4357/ab46b9}

\bibitem[{{Cummings} {et~al.}(2018){Cummings}, {Kalirai}, {Tremblay},
  {Ramirez-Ruiz}, \& {Choi}}]{cummings18}
{Cummings}, J.~D., {Kalirai}, J.~S., {Tremblay}, P.~E., {Ramirez-Ruiz}, E., \&
  {Choi}, J. 2018, \apj, 866, 21, \dodoi{10.3847/1538-4357/aadfd6}

\bibitem[{{Cunningham} {et~al.}(2024){Cunningham}, {Tremblay}, \& {W.
  O'Brien}}]{cunningham24}
{Cunningham}, T., {Tremblay}, P.-E., \& {W. O'Brien}, M. 2024, \mnras, 527,
  3602, \dodoi{10.1093/mnras/stad3275}

\bibitem[{{Dufour} {et~al.}(2008){Dufour}, {Fontaine}, {Liebert}, {Schmidt}, \&
  {Behara}}]{dufour08}
{Dufour}, P., {Fontaine}, G., {Liebert}, J., {Schmidt}, G.~D., \& {Behara}, N.
  2008, \apj, 683, 978, \dodoi{10.1086/589855}

\bibitem[{{Dunlap} \& {Clemens}(2015)}]{dunlap15}
{Dunlap}, B.~H., \& {Clemens}, J.~C. 2015, in Astronomical Society of the
  Pacific Conference Series, Vol. 493, 19th European Workshop on White Dwarfs,
  ed. P.~{Dufour}, P.~{Bergeron}, \& G.~{Fontaine}, 547

\bibitem[{{El-Badry}(2026)}]{elbadry26}
{El-Badry}, K. 2026, arXiv e-prints, arXiv:2612.05617,
  \dodoi{10.48550/arXiv.2612.05617}

\bibitem[{{Gaia Collaboration} {et~al.}(2018){Gaia Collaboration}, {Babusiaux},
  {van Leeuwen}, {Barstow}, {Jordi}, {Vallenari}, {Bossini}, {Bressan},
  {Cantat-Gaudin}, {van Leeuwen}, {Brown}, {Prusti}, {de Bruijne},
  {Bailer-Jones}, {Biermann}, {Evans}, {Eyer}, {Jansen}, {Klioner}, {Lammers},
  {Lindegren}, {Luri}, {Mignard}, {Panem}, {Pourbaix}, {Randich}, {Sartoretti},
  {Siddiqui}, {Soubiran}, {Walton}, {Arenou}, {Bastian}, {Cropper}, {Drimmel},
  {Katz}, {Lattanzi}, {Bakker}, {Cacciari}, {Casta{\~n}eda}, {Chaoul}, {Cheek},
  {De Angeli}, {Fabricius}, {Guerra}, {Holl}, {Masana}, {Messineo}, {Mowlavi},
  {Nienartowicz}, {Panuzzo}, {Portell}, {Riello}, {Seabroke}, {Tanga},
  {Th{\'e}venin}, {Gracia-Abril}, {Comoretto}, {Garcia-Reinaldos}, {Teyssier},
  {Altmann}, {Andrae}, {Audard}, {Bellas-Velidis}, {Benson}, {Berthier},
  {Blomme}, {Burgess}, {Busso}, {Carry}, {Cellino}, {Clementini}, {Clotet},
  {Creevey}, {Davidson}, {De Ridder}, {Delchambre}, {Dell'Oro}, {Ducourant},
  {Fern{\'a}ndez-Hern{\'a}ndez}, {Fouesneau}, {Fr{\'e}mat}, {Galluccio},
  {Garc{\'\i}a-Torres}, {Gonz{\'a}lez-N{\'u}{\~n}ez}, {Gonz{\'a}lez-Vidal},
  {Gosset}, {Guy}, {Halbwachs}, {Hambly}, {Harrison}, {Hern{\'a}ndez},
  {Hestroffer}, {Hodgkin}, {Hutton}, {Jasniewicz}, {Jean-Antoine-Piccolo},
  {Jordan}, {Korn}, {Krone-Martins}, {Lanzafame}, {Lebzelter}, {L{\"o}ffler},
  {Manteiga}, {Marrese}, {Mart{\'\i}n-Fleitas}, {Moitinho}, {Mora}, {Muinonen},
  {Osinde}, {Pancino}, {Pauwels}, {Petit}, {Recio-Blanco}, {Richards},
  {Rimoldini}, {Robin}, {Sarro}, {Siopis}, {Smith}, {Sozzetti}, {S{\"u}veges},
  {Torra}, {van Reeven}, {Abbas}, {Abreu Aramburu}, {Accart}, {Aerts},
  {Altavilla}, {{\'A}lvarez}, {Alvarez}, {Alves}, {Anderson}, {Andrei},
  {Anglada Varela}, {Antiche}, {Antoja}, {Arcay}, {Astraatmadja}, {Bach},
  {Baker}, {Balaguer-N{\'u}{\~n}ez}, {Balm}, {Barache}, {Barata}, {Barbato},
  {Barblan}, {Barklem}, {Barrado}, {Barros}, {Bartholom{\'e} Mu{\~n}oz},
  {Bassilana}, {Becciani}, {Bellazzini}, {Berihuete}, {Bertone}, {Bianchi},
  {Bienaym{\'e}}, {Blanco-Cuaresma}, {Boch}, {Boeche}, {Bombrun}, {Borrachero},
  {Bouquillon}, {Bourda}, {Bragaglia}, {Bramante}, {Breddels}, {Brouillet},
  {Br{\"u}semeister}, {Brugaletta}, {Bucciarelli}, {Burlacu}, {Busonero},
  {Butkevich}, {Buzzi}, {Caffau}, {Cancelliere}, {Cannizzaro}, {Carballo},
  {Carlucci}, {Carrasco}, {Casamiquela}, {Castellani}, {Castro-Ginard},
  {Charlot}, {Chemin}, {Chiavassa}, {Cocozza}, {Costigan}, {Cowell}, {Crifo},
  {Crosta}, {Crowley}, {Cuypers}, {Dafonte}, {Damerdji}, {Dapergolas}, {David},
  {David}, {de Laverny}, {De Luise}, {De March}, {de Martino}, {de Souza}, {de
  Torres}, {Debosscher}, {del Pozo}, {Delbo}, {Delgado}, {Delgado}, {Diakite},
  {Diener}, {Distefano}, {Dolding}, {Drazinos}, {Dur{\'a}n}, {Edvardsson},
  {Enke}, {Eriksson}, {Esquej}, {Eynard Bontemps}, {Fabre}, {Fabrizio},
  {Faigler}, {Falc{\~a}o}, {Farr{\`a}s Casas}, {Federici}, {Fedorets},
  {Fernique}, {Figueras}, {Filippi}, {Findeisen}, {Fonti}, {Fraile}, {Fraser},
  {Fr{\'e}zouls}, {Gai}, {Galleti}, {Garabato}, {Garc{\'\i}a-Sedano},
  {Garofalo}, {Garralda}, {Gavel}, {Gavras}, {Gerssen}, {Geyer}, {Giacobbe},
  {Gilmore}, {Girona}, {Giuffrida}, {Glass}, {Gomes}, {Granvik}, {Gueguen},
  {Guerrier}, {Guiraud}, {Guti{\'e}}, {Haigron}, {Hatzidimitriou}, {Hauser},
  {Haywood}, {Heiter}, {Helmi}, {Heu}, {Hilger}, {Hobbs}, {Hofmann}, {Holland},
  {Huckle}, {Hypki}, {Icardi}, {Jan{\ss}en}, {Jevardat de Fombelle}, {Jonker},
  {Juh{\'a}sz}, {Julbe}, {Karampelas}, {Kewley}, {Klar}, {Kochoska}, {Kohley},
  {Kolenberg}, {Kontizas}, {Kontizas}, {Koposov}, {Kordopatis},
  {Kostrzewa-Rutkowska}, {Koubsky}, {Lambert}, {Lanza}, {Lasne}, {Lavigne}, {Le
  Fustec}, {Le Poncin-Lafitte}, {Lebreton}, {Leccia}, {Leclerc},
  {Lecoeur-Taibi}, {Lenhardt}, {Leroux}, {Liao}, {Licata}, {Lindstr{\o}m},
  {Lister}, {Livanou}, {Lobel}, {L{\'o}pez}, {Managau}, {Mann}, {Mantelet},
  {Marchal}, {Marchant}, {Marconi}, {Marinoni}, {Marschalk{\'o}}, {Marshall},
  {Martino}, {Marton}, {Mary}, {Massari}, {Matijevi{\v{c}}}, {Mazeh},
  {McMillan}, {Messina}, {Michalik}, {Millar}, {Molina}, {Molinaro},
  {Moln{\'a}r}, {Montegriffo}, {Mor}, {Morbidelli}, {Morel}, {Morris},
  {Mulone}, {Muraveva}, {Musella}, {Nelemans}, {Nicastro}, {Noval},
  {O'Mullane}, {Ord{\'e}novic}, {Ord{\'o}{\~n}ez-Blanco}, {Osborne}, {Pagani},
  {Pagano}, {Pailler}, {Palacin}, {Palaversa}, {Panahi}, {Pawlak},
  {Piersimoni}, {Pineau}, {Plachy}, {Plum}, {Poggio}, {Poujoulet},
  {Pr{\v{s}}a}, {Pulone}, {Racero}, {Ragaini}, {Rambaux}, {Ramos-Lerate},
  {Regibo}, {Reyl{\'e}}, {Riclet}, {Ripepi}, {Riva}, {Rivard}, {Rixon},
  {Roegiers}, {Roelens}, {Romero-G{\'o}mez}, {Rowell}, {Royer}, {Ruiz-Dern},
  {Sadowski}, {Sagrist{\`a} Sell{\'e}s}, {Sahlmann}, {Salgado}, {Salguero},
  {Sanna}, {Santana-Ros}, {Sarasso}, {Savietto}, {Schultheis}, {Sciacca},
  {Segol}, {Segovia}, {S{\'e}gransan}, {Shih}, {Siltala}, {Silva}, {Smart},
  {Smith}, {Solano}, {Solitro}, {Sordo}, {Soria Nieto}, {Souchay}, {Spagna},
  {Spoto}, {Stampa}, {Steele}, {Steidelm{\"u}ller}, {Stephenson}, {Stoev},
  {Suess}, {Surdej}, {Szabados}, {Szegedi-Elek}, {Tapiador}, {Taris}, {Tauran},
  {Taylor}, {Teixeira}, {Terrett}, {Teyssand ier}, {Thuillot}, {Titarenko},
  {Torra Clotet}, {Turon}, {Ulla}, {Utrilla}, {Uzzi}, {Vaillant}, {Valentini},
  {Valette}, {van Elteren}, {Van Hemelryck}, {Vaschetto}, {Vecchiato},
  {Veljanoski}, {Viala}, {Vicente}, {Vogt}, {von Essen}, {Voss}, {Votruba},
  {Voutsinas}, {Walmsley}, {Weiler}, {Wertz}, {Wevers}, {Wyrzykowski},
  {Yoldas}, {{\v{Z}}erjal}, {Ziaeepour}, {Zorec}, {Zschocke}, {Zucker},
  {Zurbach}, \& {Zwitter}}]{gaia18}
{Gaia Collaboration}, {Babusiaux}, C., {van Leeuwen}, F., {et~al.} 2018, \aap,
  616, A10, \dodoi{10.1051/0004-6361/201832843}

\bibitem[{{Gaia Collaboration} {et~al.}(2026){Gaia Collaboration}, {Brown},
  {Vallenari}, {Sahlmann}, {de Bruijne}, {Prusti}, {Arenou}, {Babusiaux},
  {Bakker}, {Barbier}, \& et~al.}]{gaia26}
{Gaia Collaboration}, {Brown}, A.~G.~A., {Vallenari}, A., {et~al.} 2026, arXiv
  e-prints, arXiv:2612.06191, \dodoi{10.48550/arXiv.2612.06191}

\bibitem[{{Holl} {et~al.}(2023){Holl}, {Fabricius}, {Portell}, {Lindegren},
  {Panuzzo}, {Bernet}, {Casta{\~n}eda}, {Jevardat de Fombelle}, {Audard},
  {Ducourant}, \& et~al.}]{holl23}
{Holl}, B., {Fabricius}, C., {Portell}, J., {et~al.} 2023, \aap, 674, A25,
  \dodoi{10.1051/0004-6361/202245353}

\bibitem[{{Hollands} {et~al.}(2020){Hollands}, {Tremblay}, {G{\"a}nsicke},
  {Camisassa}, {Koester}, {Aungwerojwit}, {Chote}, {C{\'o}rsico}, {Dhillon},
  {Gentile-Fusillo}, {Hoskin}, {Izquierdo}, {Marsh}, \& {Steeghs}}]{hollands20}
{Hollands}, M.~A., {Tremblay}, P.~E., {G{\"a}nsicke}, B.~T., {et~al.} 2020,
  Nature Astronomy, 4, 663, \dodoi{10.1038/s41550-020-1028-0}

\bibitem[{{Kawka} {et~al.}(2023){Kawka}, {Ferrario}, \& {Vennes}}]{kawka23}
{Kawka}, A., {Ferrario}, L., \& {Vennes}, S. 2023, \mnras, 520, 6299,
  \dodoi{10.1093/mnras/stad553}

\bibitem[{{Kilic} {et~al.}(2024){Kilic}, {Bergeron}, {Blouin}, {Jewett},
  {Brown}, \& {Moss}}]{kilic24}
{Kilic}, M., {Bergeron}, P., {Blouin}, S., {et~al.} 2024, \apj, 965, 159,
  \dodoi{10.3847/1538-4357/ad3440}

\bibitem[{{Kilic} {et~al.}(2025{\natexlab{a}}){Kilic}, {Bergeron}, {Blouin},
  {Moss}, {Brown}, {B{\'e}dard}, {Jewett}, \& {Ag{\"u}eros}}]{kilic25a}
---. 2025{\natexlab{a}}, \apj, 979, 157, \dodoi{10.3847/1538-4357/ad9bb3}

\bibitem[{{Kilic} {et~al.}(2025{\natexlab{b}}){Kilic}, {Bergeron}, {Brown},
  {Blouin}, {Jewett}, {Moss}, {Dufour}, \& {Vincent}}]{kilic25b}
{Kilic}, M., {Bergeron}, P., {Brown}, W.~R., {et~al.} 2025{\natexlab{b}}, \apj,
  990, 62, \dodoi{10.3847/1538-4357/adf1a4}

\bibitem[{{Kilic} {et~al.}(2020){Kilic}, {Bergeron}, {Kosakowski}, {Brown},
  {Ag{\"u}eros}, \& {Blouin}}]{kilic20}
{Kilic}, M., {Bergeron}, P., {Kosakowski}, A., {et~al.} 2020, \apj, 898, 84,
  \dodoi{10.3847/1538-4357/ab9b8d}

\bibitem[{{Kilic} {et~al.}(2026{\natexlab{a}}){Kilic}, {Bergeron}, {Moss},
  {Blouin}, {Green}, {Jewett}, {Barrientos}, {Albright}, \& {Brown}}]{kilic26a}
{Kilic}, M., {Bergeron}, P., {Moss}, A., {et~al.} 2026{\natexlab{a}}, \apj,
  1000, 216, \dodoi{10.3847/1538-4357/ae43ee}

\bibitem[{{Kilic} {et~al.}(2026{\natexlab{b}}){Kilic}, {Bergeron}, {Blouin},
  {Moss}, {Green}, {Jewett}, {Barrientos}, {Albright}, {Gleason}, {Brown},
  {Vernekar}, \& {Hayden}}]{kilic26b}
{Kilic}, M., {Bergeron}, P., {Blouin}, S., {et~al.} 2026{\natexlab{b}}, \apj,
  1006, 248, \dodoi{10.3847/1538-4357/ae825f}

\bibitem[{{Kiman} {et~al.}(2022){Kiman}, {Xu}, {Faherty}, {Gagn{\'e}}, {Angus},
  {Brandt}, {Casewell}, \& {Cruz}}]{kiman22}
{Kiman}, R., {Xu}, S., {Faherty}, J.~K., {et~al.} 2022, \aj, 164, 62,
  \dodoi{10.3847/1538-3881/ac7788}

\bibitem[{{Ould Rouis} {et~al.}(2026){Ould Rouis}, {Hermes}, {Guidry}, {Cheng},
  {Kilic}, {Vincent}, {Bergeron}, {Blouin}, {Moss}, {Lopez}, \&
  {Jewett}}]{ould26}
{Ould Rouis}, L.~B., {Hermes}, J.~J., {Guidry}, J.~A., {et~al.} 2026, \apj,
  999, 146, \dodoi{10.3847/1538-4357/ae4222}

\bibitem[{{Pathak} {et~al.}(2025){Pathak}, {Blouin}, \& {Herwig}}]{pathak25}
{Pathak}, P., {Blouin}, S., \& {Herwig}, F. 2025, \apj, 983, 158,
  \dodoi{10.3847/1538-4357/adc10f}

\bibitem[{{Pelletier} {et~al.}(1986){Pelletier}, {Fontaine}, {Wesemael},
  {Michaud}, \& {Wegner}}]{pelletier86}
{Pelletier}, C., {Fontaine}, G., {Wesemael}, F., {Michaud}, G., \& {Wegner}, G.
  1986, \apj, 307, 242, \dodoi{10.1086/164410}

\bibitem[{{Rebassa-Mansergas} {et~al.}(2021){Rebassa-Mansergas}, {Maldonado},
  {Raddi}, {Knowles}, {Torres}, {Hoskin}, {Cunningham}, {Hollands}, {Ren},
  {G{\"a}nsicke}, \& et~al.}]{rebassa21}
{Rebassa-Mansergas}, A., {Maldonado}, J., {Raddi}, R., {et~al.} 2021, \mnras,
  505, 3165, \dodoi{10.1093/mnras/stab1559}

\bibitem[{{SDSS Collaboration} {et~al.}(2026){SDSS Collaboration},
  {Aghakhanloo}, {Aguilar}, {Aird}, {Almeida}, {Sanabria Alonso}, {Andales},
  {Anderson}, {Arseneau}, {Gonz{\'a}lez {\'A}vila}, \& et~al.}]{sdss26}
{SDSS Collaboration}, {Aghakhanloo}, M., {Aguilar}, D., {et~al.} 2026, arXiv
  e-prints, arXiv:2607.26149, \dodoi{10.48550/arXiv.2607.26149}

\bibitem[{{Shen} {et~al.}(2023){Shen}, {Blouin}, \& {Breivik}}]{shen23}
{Shen}, K.~J., {Blouin}, S., \& {Breivik}, K. 2023, \apjl, 955, L33,
  \dodoi{10.3847/2041-8213/acf57b}

\bibitem[{{Tremblay} {et~al.}(2019){Tremblay}, {Fontaine}, {Fusillo}, {Dunlap},
  {G{\"a}nsicke}, {Hollands}, {Hermes}, {Marsh}, {Cukanovaite}, \&
  {Cunningham}}]{tremblay19}
{Tremblay}, P.-E., {Fontaine}, G., {Fusillo}, N. P.~G., {et~al.} 2019, \nat,
  565, 202, \dodoi{10.1038/s41586-018-0791-x}

\bibitem[{{Venner} {et~al.}(2023){Venner}, {Blouin}, {B{\'e}dard}, \&
  {Vanderburg}}]{venner23}
{Venner}, A., {Blouin}, S., {B{\'e}dard}, A., \& {Vanderburg}, A. 2023, \mnras,
  523, 4624, \dodoi{10.1093/mnras/stad1719}

\bibitem[{{Vincent} {et~al.}(2024){Vincent}, {Barstow}, {Jordan}, {Mander},
  {Bergeron}, \& {Dufour}}]{vincent24}
{Vincent}, O., {Barstow}, M.~A., {Jordan}, S., {et~al.} 2024, \aap, 682, A5,
  \dodoi{10.1051/0004-6361/202347694}

\bibitem[{{Wu} {et~al.}(2022){Wu}, {Xiong}, \& {Wang}}]{wu22}
{Wu}, C., {Xiong}, H., \& {Wang}, X. 2022, \mnras, 512, 2972,
  \dodoi{10.1093/mnras/stac273}

\end{thebibliography}

\end{document}